\documentclass{article}
\usepackage{graphicx} 
\usepackage{amsmath}
\numberwithin{equation}{section} 
\usepackage{subcaption}
\usepackage{array}
\usepackage{tabularx} 
\usepackage{geometry}
\usepackage{booktabs}
\usepackage{comment}

\usepackage{authblk}

\title{Thermodynamics of Asset Allocation\\
}

\author{Revant Nayar\thanks{FMI Technologies LLC} \and
        Ravindra Koneru\thanks{Euclidean Capital}}
        
\date{2026}
\begin{document}

\maketitle
\begin{abstract}
Going beyond conventional mean–variance optimization, we develop a thermodynamically motivated framework for portfolio allocation. Portfolio free energy incorporates two distinct temperatures: an allocation temperature, linked to economic policy uncertainty, controls diversification; a return temperature, linked to financial stress, governs the penalty on higher moments of returns. Together, they allow allocations to respond separately to forecast uncertainty and fat-tailed return risk, with applications including the Wealth Allocation Framework.

\end{abstract}
\section{Axioms}
\subsection{Fundamental Axioms(Thermodynamic Approach to Markets)}
We start with a minimal set of axioms, from which our thermodynamic picture will naturally emerge:
\begin{itemize}
    \item We have money as an atomic unit of wealth, which can be in any of the different asset types in the portfolio
    
    \item There exists a global market as a collection of assets, and an individual portfolio as a subsystem within that, consisting of a portfolio of assets in the same or a different ratio. 

    \item There exist at least two forces in the system- strong forces caused by the government and central banks, and individual investors with strong network effects.  


    \item It makes sense to define a statistical averaging procedure for observables in the markets, akin to thermodynamics. As part of this, we use the free energy as the fundamental quantity in the optimization. 





    \item An individual agent/portfolio has incomplete information about the future; i.e., there are multiple microstates (in both our portfolio and the state of the world) consistent with a given free energy. We represent this uncertainty by a probability distribution over the microstates. Both sources of uncertainty must increase the free energy (or, equivalently, the risk functional). The only functional form consistent with additivity and continuity is $ln \Omega$, where $\Omega$ counts the number of microstates, giving rise to a term proportional to $\sum_{i}p_{i} ln p_{i}$. We call this ``entropy.'' We have two entropies: one penalizes uncertainty in our portfolio estimates, and the other penalizes the effect of large unforeseen shocks/tails on the portfolio.

    \item There is one dimensionful constant multiplying each entropy in the free energy expansion.
\begin{equation}
F = U - \lambda_{1} \int p \ln p \, dp - \lambda_{2} \sum_{i} w_{i} \ln w_{i}
\end{equation}
We call these the ``return temperature'' and ``allocation temperature,'' respectively. They determine how large—and how destabilizing—the effects of uncertainty in our estimation of optimal weights ($w$) or return estimates ($r$) can be on $F$. Here, entropy is not a proxy for volatility. It is a broader objective function that includes tail risks, liquidity, boundary risks, etc. The conjugate temperature is a measure of uncertainty around the specification of the energy (including all moments), rather than a measure of variance.

\end{itemize}

\section{Free Energy Formulation}
\subsection{Gibbs-Helmholtz Picture}
We will construct a map between pressure, volume, temperature, and macroeconomic variables. In the Gibbs picture, the free energy at constant $T$, $P$ and $\mu$ is written as:
\begin{equation}
 dF = dU - \sum_{i} T_{i} \, dS_{i} + P \, dV - \mu \, dN
\end{equation}
Note that in multiscale systems we can have more than one temperature and entropy; e.g., spin glass systems. In our case, we have two dimensions across which microstates can be defined: cross-sectional and temporal. These correspond to two different entropies and their corresponding temperatures—an allocation temperature and a macroeconomic (return) temperature—that appear in the expansion:
\begin{equation}
F^{i} = U^{i} - S^{i}_{\mathrm{alloc}} T^{i}_{\mathrm{alloc}} - S^{i}_{\mathrm{ret}} T^{i}_{\mathrm{ret}} + P^{i} V^{i} - \mu^{i} N^{i}
\end{equation}
Here, $i$ refers to either the portfolio or the market.
We can set the allocation entropy and temperature to those of the market, or to values that reflect our views. Each of these thermodynamic variables has a financial interpretation when applied to the market as a whole, as well as to our specific portfolio. The primary punchline of this paper is that we will consider free energy as our preferred measure of risk, rather than volatility.
We can ask whether two-temperature systems are common in physics. Indeed, multi-temperature systems are common in spin glass models. The closest analogs are multiscale slow--fast systems such as the TAP model \cite{biroli_kurchan_2000}, which has two entropies: the intra-well entropy (fast) and the configurational entropy (slow). Analogous to our case, one tells you how well we are thermalized to a given equilibrium, and the other tells us the probability of moving to a new equilibrium.
\subsection{Internal Energy}
We can figure out what the thermodynamic description of the market is, before looking at that of our specific portfolio. We postulate that the energy term in markets has a similar form to the Markowitz approach:
\begin{equation}
U = - w_{i}\mu_{i} + \lambda w_{i}\Sigma_{ij} w_{j} 
\end{equation}
Where $\mu_{i}$ is the mean and $\Sigma$ is a covariance matrix. This is easy enough to justify, given that most market participants seek to minimize this particular objective. We also use an alternative form:
\begin{equation}
U = - w_{i}\mu_{i} + B \sqrt{w_{i}\Sigma_{ij} w_{j}}
\end{equation}
This has the advantage that the free parameter is dimensionless in the volatility, and is consistent with a maximal Sharpe objective. 
\subsection{Temperature/Entropy}
The entropy depends on how we define the microstates, and there may be more than one reasonable choice. In general, we define a set of microstates of the system and define the entropy in terms of the number of microstates that correspond to a given macroscopic configuration. It is measured as:
\begin{equation}
S=\sum p_{i} \ln p_{i}
\end{equation}
where $p_{i}$ is the probability of a microstate. There is no unique way to define microstates; we can consider microstates in time or in the space of allocations.

In this framework, the effective market temperature $T$ is not a measure of volatility per se, but rather of fragility. Financially, temperature is \textbf{the degree to which small shocks are amplified by liquidity, credit, and correlation channels into large fluctuations, thereby governing the susceptibility of portfolios to variance and fat-tail risks.}
It can be tied to macroeconomic uncertainty or uncertainty in our estimation of portfolio parameters. We have two options:
\begin{itemize}
    \item Allocation Entropy (Market): This is the entropy $\sum_{i} w_{i}ln \frac{w_{i}}{c_{i}}$, where $\sum_{i} w_{i}$ are the normalized market caps and $c_{i}$ are the respective market caps. This is a specific case of allocation entropy where the reference distribution is market-cap weighted allocation. We could choose others; eg. equal weighted or a risk-parity allocation portfolio. 
    \item Allocation Entropy (Portfolio): This is the entropy $\sum w_{i}ln w_{i}$, where $w_{i}$ are allocations to PC components. For the market, this is a measure of market breadth; i.e., how diversified the cash flow in the market is. For a portfolio, it is a measure of diversification of the portfolio itself. The equally weighted portfolio has maximal entropy, and the fully concentrated one has minimal entropy. This implies:
    \begin{equation}
    F=-\sum_{i} w_{i} \mu_{i}+ \sum_{ij} B\,\sqrt{w_{i} \Sigma_{ij}w_{j}}+\sum_{i} T\,(w_{i} \ln w_{i})
    \end{equation}
    As $T \to 0$, we recover the mean--variance portfolio. As temperature increases, we move along increasingly orthogonal directions. As $T \to \infty$, we spread equally across all assets, or in proportion to the market cap or the reference distribution. In other words, we diversify more for the same risk level.
    As $T \to T +\delta T$, we become more diversified.

    \item Return Entropy (Market): This comes from Shannon entropy of the returns:
    \begin{equation}
    S=\int p(x) \ln p(x)\, dx
    \end{equation}
    This is given by the Edgeworth expansion, which expresses the entropy in terms of the Non-Gaussian terms in the portfolio. We have:
    \begin{equation}
    S_{\text{Edgeworth}}=S_{\text{ref}}-c_{3}\gamma_{3}^{2}-c_{4}\gamma_{4}^{2}
    \end{equation}
    The Gaussian has maximal entropy; in that case, $S_{ref}=ln(2 \pi e)$. Any non-trivial skewness, kurtosis, or bimodality reduces the entropy.

    \item Return Entropy (Portfolio): This comes from Shannon entropy of the returns:
    \begin{equation}
    S=\int p(x) \ln p(x)\, dx
    \end{equation}
    This is given by the Edgeworth expansion, which expresses the entropy in terms of the Non-Gaussian terms in the portfolio. We have:
    \begin{equation}
    S_{\text{Edgeworth}}=S_{\text{ref}}-c_{3}\gamma_{3}^{2}-c_{4}\gamma_{4}^{2}
    \end{equation}
    If we allow for different mean and std we get:
    \begin{equation}
    S_{\text{Edgeworth}}=S_{\text{ref}}-\frac{(\Delta \mu)^{2}}{2\sigma^{2}}-\frac{(\Delta \sigma)^{2}}{2\sigma^{2}}-c_{3}\gamma_{3}^{2}-c_{4}\gamma_{4}^{2}
    \end{equation}
    So the Gaussian has maximal entropy and in that case $S_{ref}=ln(2 \pi e)$. Any non-trivial skewness, kurtosis or bimodality reduces the entropy. 
    However here, we expand around the homogenous distribution and in that case, $c_{3}\approx 0.8,c_{4}\approx 1.06$. 
    This implies:
    \begin{equation}
    F=w_{i} \Sigma_{ij}w_{j}-w_{i} \mu_{i}-T\Bigl(\ln(2 \pi e)-0.8\,(w_{i}w_{j}w_{k} g_{ijk})^{2}-1.06\,(w_{i}w_{j}w_{k} w_{l} \kappa_{ijkl})^{2}\Bigr)
    \end{equation}
    As $T \to 0$, we go to the mean-standard deviation or minimum free energy portfolio in the general case. As $T \to \infty$, the free energy is just given by the entropy term:
    \begin{equation}
    F=-T\Bigl(\ln(2 \pi e)-0.8\,(w_{i}w_{j}w_{k} g_{ijk})^{2}-1.06\,(w_{i}w_{j}w_{k} w_{l} \kappa_{ijkl})^{2}\Bigr)
    \end{equation}
    we allocate to the maximal entropy direction with the minimum fat tails.  

\end{itemize}
\begin{table}[h!]
\centering
\small
\setlength{\tabcolsep}{4pt}
\renewcommand{\arraystretch}{1.15}
\begin{tabularx}{\textwidth}{|>{\raggedright\arraybackslash}p{0.22\textwidth}|>{\raggedright\arraybackslash}p{0.22\textwidth}|>{\raggedright\arraybackslash}X|}
\hline
\textbf{Thermodynamic Variable} & \textbf{Portfolio Interpretation} & \textbf{Macroeconomic/Market Interpretation} \\
\hline
Atomic Unit/Capacity to do work & Money & Money \\
\hline
Return Temperature ($T_{ret}$) & Market fragility / shock amplification & Financial Stress Index (VIX credit stress, funding costs, correlation spikes, interest rate surprises) \\
\hline
Return Entropy ($S_{ret}$) & Portfolio Tail Risk Measure & Tail Risk Measure for the Market \\
\hline
Allocation Temperature ($T_{all}$) & Uncertainty in portfolio forecasts & Economic Policy Uncertainty Index/World Uncertainty Index \\
\hline
Allocation Entropy ($S_{all}$) & Diversification of portfolio & Dispersion of strategies, cross-sectional variance, herding vs. diversification, effective number of trades \\
\hline
Free Energy ($F$) & Portfolio objective (return vs. fluctuation cost) & Trade-off between expected returns, volatility, skewness, kurtosis under market conditions \\
\hline
\end{tabularx}
\caption{Mapping of thermodynamic variables into financial/macroeconomic interpretations.}
\label{tab:thermo_mapping}
\end{table}



In direct analogy to physics, where temperature quantifies the propensity of microscopic fluctuations to destabilize macroscopic order, here $T$ captures the market’s tendency for small disturbances to cascade into systemic outcomes. It is related to the macroeconomic environment. 

\subsection{Proxies for Market Parameters}
We have three parameters that characterize thermal equilibrium—$T_{ret}$, $T_{all}$, and $\mu$. We can either choose these to reflect our views or thermalize with respect to the market; i.e., adopt proxies for these quantities in the broader market.

\begin{itemize}
    \item \textbf{Macroeconomic Temperature (for market or portfolio):} We can write an expansion for the macroeconomic temperature as
\begin{equation}
T^{\text{macro}}_{t}=T_{0}+\alpha_{1} \mathrm{VIX}_{t}+\alpha_{2} \mathrm{CDX}_{t}+\alpha_{3} \mathrm{LQI}^{-1}+\alpha_{4} r_{t}
\end{equation}

 %
 Here, implied volatility (VIX), credit spreads (CDX), the liquidity index (LQI), and the interest rate $r_{t}$ all contribute to market temperature at any point in time. We can use the (St. Louis Fed) Financial Stress Index (FSI) as a direct proxy, since it uses VIX, credit spreads, and liquidity measures \cite{fred_stlfsi4}.

   As interest rates rise, temperature can spike, and the volatility term dominates more and more. Hence, we are shifted away from aspirational assets toward safety assets. As rates fall, the relative importance of the odd terms (mean and skewness) rises, shifting the optimal allocation away from safety and toward aspirational assets, where these two are large and positive. Policy shifts can be modeled as $T \to T+ \delta T$. As our portfolio is coupled to the market, it will thermalize to the new equilibrium. We can quantify how a perturbation in any one of the components of temperature affects rates.

   \item \textbf{Allocation Temperature (for market or portfolio):} For the allocation temperature $T_{alloc}$, one can use the World Uncertainty Index or the Economic Policy Uncertainty Index \cite{fred_usepuindxd}. This rises when geopolitical uncertainty increases, which may or may not be accompanied by an increase in financial stress. Indeed, we have seen WUI and EPU spike in 2025 without a corresponding spike in FSI. The optimizer then forces us to diversify more, without necessarily shifting to safety assets. In the limit $T_{alloc} \to \infty$, we move to an equally weighted (market-weighted) portfolio. This can be interpreted as the statement that, in times of maximum uncertainty, we subscribe to EMH and invest in the market.

    \item \textbf{Chemical Potential:} A proxy for this is the inverse of a cross-asset liquidity index such as NFCI. When this spikes, we have a liquidity crisis and a ``flight to liquidity.''

\end{itemize}

\subsection{Dimensional Considerations}
Note that free energy is a dimensionful quantity with the same dimensions as returns. Internal energy also has dimensions of returns; so do temperature, chemical potential, and volume. Entropy, particle number, and pressure are dimensionless. This can be expressed in equation form as follows:


We must distinguish quantities that are intrinsic properties of assets from those that are macroscopic thermodynamic parameters characterizing a given thermal equilibrium. While each asset type has its own pressure, entropy, and liquidity (particle number), temperature, chemical potential, and volume characterize the portfolio as a whole. In the standard mean--variance framework, we can express risk aversion through a single parameter $\lambda$ when optimizing $\mu- \lambda w^{T}\Sigma w$. We choose mean--variance instead of mean--standard deviation. Here, $\lambda$ is replaced by the dimensionless $B$ by the following relation
$B=\lambda \sqrt{w^{\top} \Sigma w}$. 
In practice we may choose $B=\lambda \, \sigma_{\text{target}}$. Thus if we use $\lambda=3$ in Markowitz and target 10 percent annualised volatility, we will get $B=0.3$
In addition to $\lambda$ / $B$, we have similar parameters ($T_{macro}$,$T_{alloc}$, $L$ and $\mu$) we can use to express our minimum wealth level, as well as our estimates of financial stress, macroeconomic uncertainty and liquidity. We can avoid fixing them by setting them to that of the market
$\\
T_{\text{macro}}=\mathrm{FSI},\quad T_{\text{alloc}}=\mathrm{WUI},\quad 
\\
$\cite{fred_stlfsi4,fred_usepuindxd}
Upon setting the temperatures to 0, we recover Markowitz.
\section{Simulated Cases}
Here, we work out the allocations for simulated assets and show that we get the expected results. Here, mean, variances and moments are all known so is important to confirm the allocations are expected. For all these cases, we set the dimensionless parameter $B=1$, which follows whatis typically seen in physics.
\subsection{Three Bonds}
\begin{figure}
    \centering
    \includegraphics[width=0.25\textwidth]{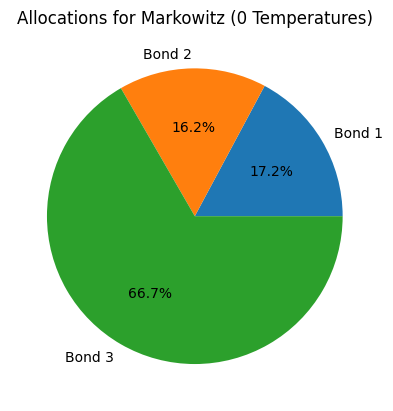}
    \caption{Three Bond Asset Allocation ($T_{ret}=0,T_{alloc}=0$ or Markowitz)}

    \centering
    \includegraphics[width=0.25\textwidth]{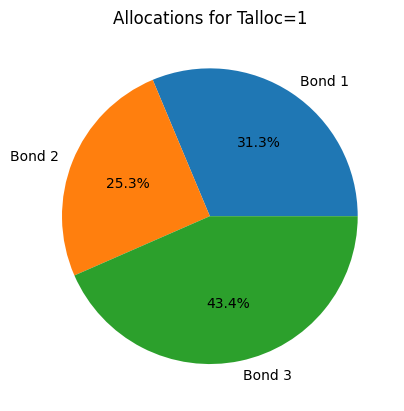}
    \caption{Three Bond Asset Allocation $T_{ret}=0,T_{alloc}=1$}
\end{figure}


Now let us say we have three government bonds with risk-free rates $\mu_{i}$ and volatility $\sigma_{i}$ with 0 correlation.
Our free energy is
\begin{equation}
F=U_{i}=\sum_{i}\bigl(-w_{i} \mu_{i}+B w_{i} \sigma_{i}\bigr)
\end{equation}
We set the dimensionless constant $B$ to 1, and can show that we will always get a corner solution $w_{k}=1, w_{i \neq k}=0$.
Where
\begin{equation}
k=\operatorname*{argmax}_{i}\,(\mu_{i}-B \sigma_{i})
\end{equation}
Assume a risk-free rate $r_{f}$, then:
\begin{equation}
\mu_{i}=\langle r\rangle-r_{f}
\end{equation}
Here $T_{alloc}=0$.
Here we have:
\begin{equation}
\mu=\{0.02,0.03,0.045\},\qquad \sigma=\{0.02,0.04,0.03\}
\end{equation}
The solution is
\begin{equation}
w=(0,0,1)
\end{equation}
However if we consider the full objective, it will diversify a bit:
\begin{equation}
F=U_{i}=\sum_{i}\Bigl(-w_{i} \mu_{i}+B \sqrt{w_{i} \Sigma_{i} w_{j}}\Bigr)
\end{equation}
Typically in Markowitz, we would have an objective function of the form:
\begin{equation}
U=\sum_{i}\Bigl(-w_{i} \mu_{i}+\lambda w_{i} \Sigma_{i} w_{j}\Bigr)
\end{equation}
Note the difference in Markowitz is that ours is a mean--standard deviation framework rather than mean--variance. Here instead of the risk aversion parameter $\lambda$ with dimensions $1/\sigma$, we have the dimensionless parameter $B$.
As before we set $B=1$. Here it gives the result:
\begin{equation}
w=(0.17,0.16,0.66)
\end{equation}

\subsection{Three Bonds with Uncertainty (Finite Allocation T)}
At finite allocation temperature, we add the entropy term to get:
\begin{equation}
F=U-TS=\sum_{i}\Bigl(-w_{i} \mu_{i}+B \sqrt{w_{i} \Sigma_{i} w_{j}}-\tilde{T}_{\text{all}}\, S(w_{i})\Bigr)
\end{equation}
We write:
\begin{equation}
\tilde{T}_{\text{all}}=\sigma T_{\text{all}}
\end{equation}
Here $T_{\text{all}}$ is the dimensionless temperature, and the dimension-1 temperature is derived by multiplying it by the volatility. The allocation temperature is:
\begin{equation}
S_{\text{all}}(w)=w_{i} \ln w_{i}
\end{equation}
This causes some uncertainty, and will reflect that by diversifying more rather than picking the corner solution. Usually this will be better out-of-sample because there will always be uncertainty around our sample estimates.
If we set $T_{\text{all}}=0.1$ (which would be a medium shock) we get:
\begin{equation}
w=(0.22,0.18,0.58)
\end{equation}
If we set $T_{\text{all}}=1$ (which would be a fairly large shock of order 1) we get a more equal allocation:
\begin{equation}
w=(0.31,0.25,0.43)
\end{equation}
As $T_{\text{all}}=100$, we get equal allocation
\begin{equation}
w=(0.33,0.33,0.33)
\end{equation}
We maximally diversify with maximal uncertainty, in accordance with the market cap. In the case of equal market cap, we have an equally weighted combination.
We can consider the three bonds with Uncertainty (Finite Return T).
\begin{equation}
F=U-TS=\sum_{i}\Bigl(-w_{i} \mu_{i}+B \sqrt{w_{i} \Sigma_{i} w_{j}}-\tilde{T}_{\text{all}}\, S(w_{i})-\tilde{T}_{\text{ret}}\, S_{\text{ret}}(w_{i})\Bigr)
\end{equation}
We define the dimensionless $T_{\text{ret}}$:
\begin{equation}
\tilde{T}_{\text{ret}}=\sigma T_{\text{ret}}
\end{equation}
Here a drop in temperature pushes us towards larger allocation to the least fat-tailed bond. However, the bonds have by construction zero skewness and kurtosis, so it does not affect allocations too much.
 


\subsection{Mean-Variance (Three Assets)}

\begin{figure}
    \centering
    \includegraphics[width=0.25\textwidth]{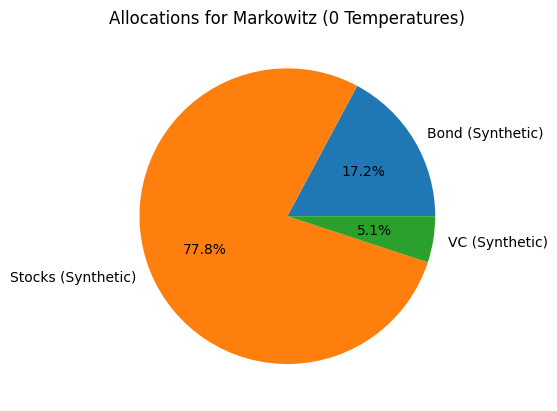}
    \caption{Synthetic Asset Allocation ($T_{ret}=0, T_{alloc}=0$ or Markowitz)}

    \includegraphics[width=0.25\textwidth]{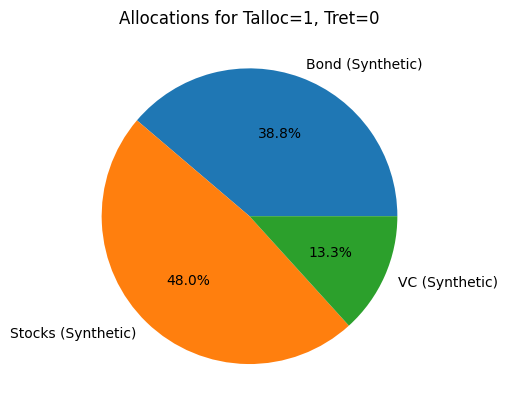}
    \caption{Synthetic Asset Allocation ($T_{alloc}=1,T_{ret}=0$)}

    \includegraphics[width=0.25\textwidth]{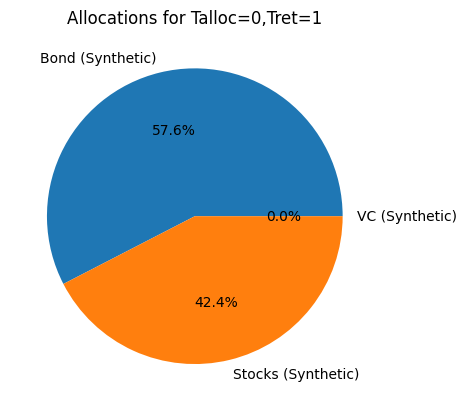}
    \caption{Synthetic Asset Allocation ($T_{ret}=1,T_{alloc}=0$)}
\end{figure}

We use the following free energy:
\begin{equation}
F=w_{i} \mu_{i}-B \sqrt{w_{i} \Sigma_{ij} w_{j}}
\end{equation}
We have the following three assets with the following first four moments:
\begin{equation}
\begin{aligned}
\mu&=\{0.03,0.12,0.15\},\\
\sigma&=\{0.05,0.10,0.45\},\\
\nu_{3}&=\{0.0,-0.5,1.0\},\\
\nu_{4}&=\{3.0,6.0,10.0\}
\end{aligned}
\end{equation}
These include a 'bond-like', 'stock-like' and 'VC-like' asset. Here we have a dimensionless risk aversion parameter $B$, and have a non-convex optimisation problem as opposed to vanilla Markowitz.
We get:
\begin{equation}
w=(0.17,0.77,0.05)
\end{equation}

\subsubsection{Mean-Variance with Uncertainty (Finite T)}
In usual Markowitz we do not account for the uncertainty in our estimation of means, covariances etc. In Markowitz with finite temperature, we get the following:
\begin{equation}
F=A w_{i} \mu_{i}-B \sqrt{w_{i} \Sigma_{ij} w_{j}}-\tilde{T}_{\text{all}}\, S_{\text{all}}(w_{i})-\tilde{T}_{\text{ret}}\, S_{\text{ret}}(w_{i})
\end{equation}
This diversifies our allocations a bit as opposed to the usual mean-variance framework, if we set $T=\sigma$ (essentially setting the dimensionless prefactor to 1). For $T_{\text{all}}=1$ we get:
\begin{equation}
w=(0.38,0.47,0.13)
\end{equation}
For $T_{\text{ret}}=1$ we get:
\begin{equation}
w=(0.57,0.42,0)
\end{equation}
Here the aspirational assets have fat tails, so they are disproportionately penalised.

\subsection{Free Parameters}
We have the free parameters, all of which are dimensionless:
\begin{itemize}
    \item B is the dimensionless risk aversion parameter, set to 1
    \item $T_{all}$ is the allocation temperature, set to 0 to recover Markowitz and 1 to capture a 'unit increase in uncertainty' in our cross sectional distribution. 
    \item $T_{ret}$ is the return temperature, set to 0 to recover Markowitz and 1 to capture a 'unit increase in uncertainty' in our temporal distribution. 
\end{itemize}


\begin{figure}
    \centering
    \includegraphics[width=0.75\textwidth]{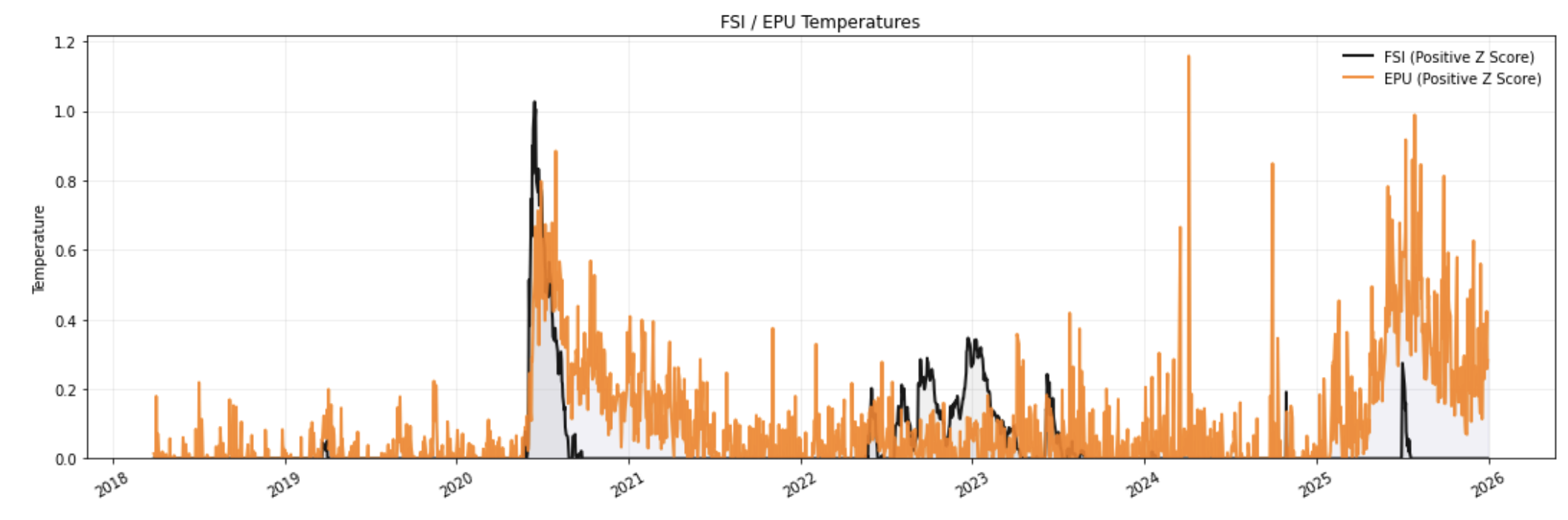}
    \caption{Visualizing $T_{alloc}$ and $T_{ret}$}
\end{figure}

\section{Case Studies in Wealth Management}
We examine commonly used portfolios and allocations in wealth management, such as equity--bond allocations, equity factor allocations, or geographical allocations. We simulate these over eight years, from January 2018 to January 2026. For each type of allocation, we compare three portfolios:
\begin{itemize}
    \item Dynamic Markowitz (with an expanding window to calibrate statistical moments)
    \item Dynamic Markowitz with heuristic minimums (minimum 10\% exposure to each bucket)
    \item Thermodynamic framework (with $T_{alloc}$ controlled by EPU and $T_{ret}$ controlled by FSI)
\end{itemize}
We choose the temperatures to be the positive z-scores of the measures used ($T_{ret}=FSI_{z}$ and $T_{alloc}=EPU_{z}$), thereby coupling the portfolio temperature to that of the market. This shows us how the allocations deviate dynamically from the Markowitz regime, depending on the macroeconomic environment. We plot the aggregate PnL, without compounding or leverage.
\subsection{Setup}
Note that $T_{alloc}=0$ and $T_{ret}=0$ in the thermodynamic framework recovers Markowitz. In each case, we use the same value of $B$, chosen to be 2.5 such that it gives sensible allocations in the Markowitz case (zero temperature). The thermodynamic portfolio outperforms, on a risk-adjusted basis, Markowitz and Markowitz plus heuristics in all the cases tried. 
Note that there is no lookahead bias in the temperatures, which are dynamic and point-in-time. 
We use the following proxies:
\begin{itemize}
    \item For the equity--bond portfolio, we use SPY for equities and BSV for bonds.
    \item For geographical portfolios, we use SPY for the U.S. market, HEFA for developed markets (ex-U.S.), and HEEM for emerging markets.
\end{itemize}
We use daily data with an expanding window (starting at 60 days and continuing until the end of the eight-year backtest). We source the price and volume data from Polygon.io, and EPU and FSI from the Federal Reserve websites. Note that we take the positive z-scores of FSI and EPU as measures of financial stress and macroeconomic uncertainty. We use data from January 2018 to January 2026. We do not use a sample mean and standard deviation, but theoretical values. The means used are 0 for FSI and 100 for EPU. The standard deviations are 1 for FSI and 40 for EPU.
\begin{table}[htbp]
    \centering
    \caption{Return Profile by Asset}
    \label{tab:return-profile-asset}
    \begin{tabular}{lcccc}
        \toprule
        Asset & BSV & SPY & HEFA & HEEM \\
        \midrule
        Annualized Returns & 0.27\% & 12.57\% & 10.44\% & 6.28\% \\
        Standard Deviation & 2.62\% & 19.51\% & 16.58\% & 18.55\% \\
        Sharpe & 0.11 & 0.70 & 0.68 & 0.42 \\
        Max Drawdown & -11.08\% & -34.10\% & -32.39\% & -33.53\% \\
        \bottomrule
    \end{tabular}
\end{table}
\begin{figure}
    \centering
    \includegraphics[width=0.75\textwidth]{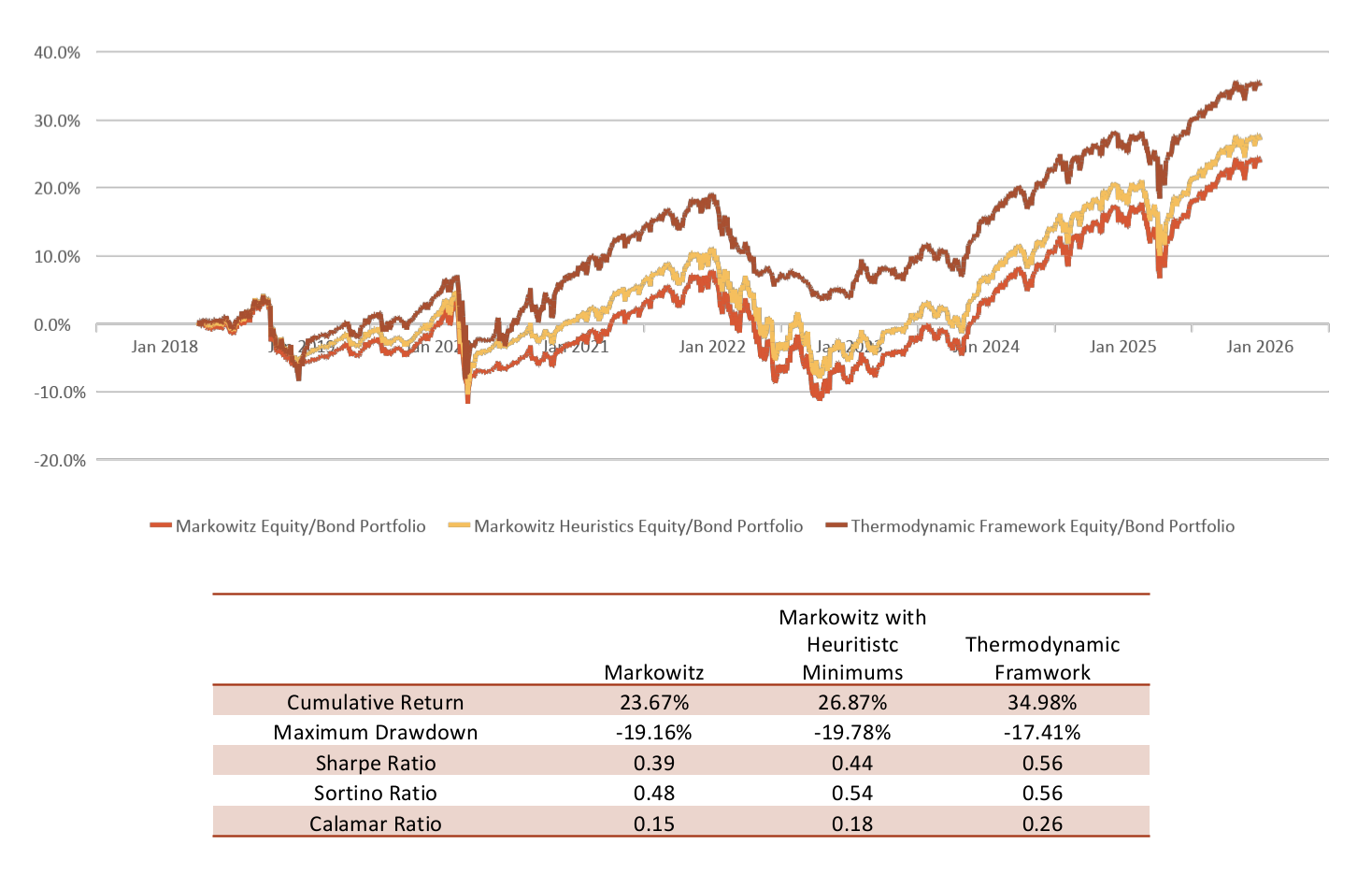}
    \caption{Equity-Bond Asset Allocations}
\end{figure}
\begin{figure}
    \centering
    \includegraphics[width=0.75\textwidth]{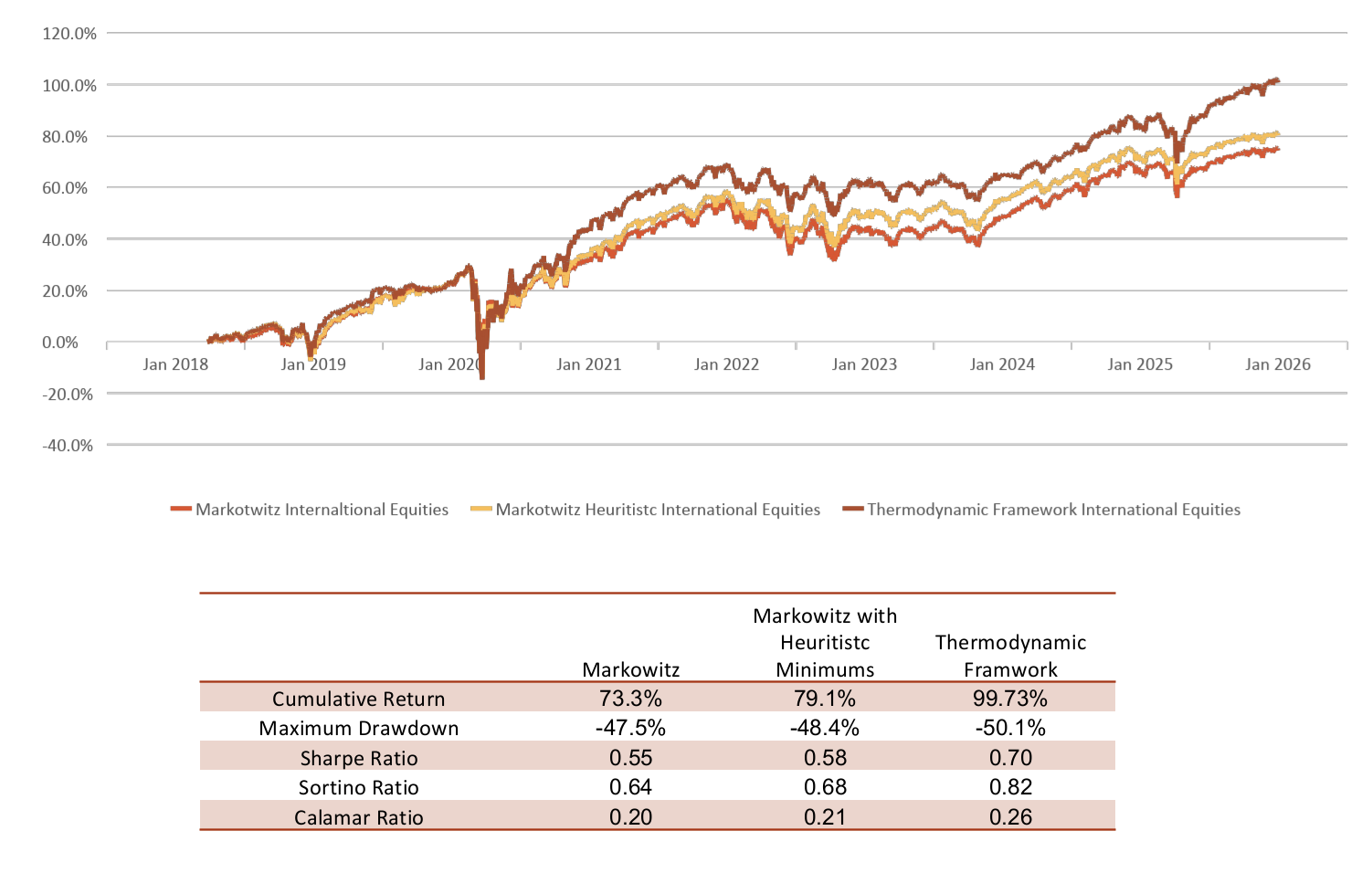}
    \caption{Geographical Allocations}
\end{figure}
\subsection{Equity--Bond Portfolio}
We start with a commonly used portfolio in wealth management: equities and bonds. The simplest example is the fixed 60--40 portfolio with 0.4 weight in bonds and 0.6 in equities, which is achieved at approximately $B=2.5$ at equilibrium. For bonds, we use BSV and for equities, we use SPY. Our results are summarized in Table~\ref{tab:avg-eb-alloc}.

\begin{table}[htbp]
    \centering
    \caption{Average allocations to equities and bonds (January 2018--January 2026).}
    \label{tab:avg-eb-alloc}
    \begin{tabular}{lcc}
        \toprule
        Framework & Average bond allocation & Average equity allocation \\
        \midrule
        Dynamic Markowitz & 54.9\% & 45.1\% \\
        Dynamic Markowitz + heuristic minimums & 54.6\% & 45.4\% \\
        Thermodynamic framework ($T_{alloc}=EPU_{z},\,T_{ret}=FSI_{z}$) & 49\% & 51\% \\
        \bottomrule
    \end{tabular}
\end{table}




We can visualize how the allocations vary with time, with a much higher allocation to bonds in December 2018, March 2020, and much of 2022--2023, when FSI was up. When EPU was high but FSI was low (such as April 2025 and the second half of 2020), it roughly yielded a 50-50 allocation to equities and bonds. Introducing heuristic minimums does improve the Sharpe, Sortino, and Calmar ratios by forcing diversification, but it is not dynamic so does not change allocations in times of great uncertainty or financial stress. The thermodynamic framework further improves Sharpe, Sortino, and Calmar by virtue of reducing most of the drawdowns in financially stressed regimes.
\subsection{Geographical Allocations}
In wealth management, there is the question of determining allocations across geographies. The three buckets we will consider are developed markets (ex-U.S.), the U.S. market, and emerging markets.
Our framework allocates more to developed markets (HEFA) in times of financial stress (such as 2022), and also allocates to emerging markets (HEEM) in times of policy uncertainty. The allocations are $\{0.455,0.428,0.117\}$, hence more diversified.
In times of high policy uncertainty but low financial stress (such as 2025), we allocate more to emerging markets (HEEM). This appears better than statically allocating 10\% to emerging markets (Markowitz with heuristics), in which case our optimization yields $\{0.304,0.596,0.1\}$, where we face higher drawdowns in December 2018 and 2022 since we do not dynamically adjust allocations to account for financial stress.

\begin{table}[htbp]
    \centering
    \caption{Average geographical allocations (January 2018--January 2026).}
    \label{tab:avg-geo-alloc}
    \begin{tabular}{lccc}
        \toprule
        Framework & HEFA & SPY & HEEM \\
        \midrule
        Dynamic Markowitz & 35.3\% & 64.7\% & 0.0\% \\
        Dynamic Markowitz + heuristic minimums & 30.4\% & 59.6\% & 10.0\% \\
        Thermodynamic framework ($T_{alloc}=EPU_{z},\,T_{ret}=FSI_{z}$) & 45.5\% & 42.8\% & 11.7\% \\
        \bottomrule
    \end{tabular}
\end{table}
\section{Conclusion}
We have introduced a thermodynamic approach to portfolio construction, where we minimize a free energy instead of a mean-variance optimization. This framework accounts for two dimensions of uncertainty in terms of temperatures and entropies, which diversifies our portfolio appropriately and dynamically adapts to macroeconomic shocks. We apply it to wealth management case studies, and find improvements in the risk-return characteristics on using the free energy framework, over Markowitz and also Markowitz with heuristic minimums.

\section*{Acknowledgments}
We thank Ashvin Chhabra for his valuable contributions to this work, particularly for proposing the thermodynamic approach to WAF and for insightful discussions that helped shape its direction.
We also thank Jack Sarkissian for fruitful discussions during
the early stages of this project, and Christos Koutsoyiannis for useful suggestions at its later stages.

\newpage

\bibliographystyle{plain}
\nocite{*}
\bibliography{references}

\end{document}